\documentclass[%
  aps,
  prb,                
  10pt,
  twocolumn,
  superscriptaddress,
]{revtex4-2}

\usepackage[utf8]{inputenc}
\usepackage[T1]{fontenc}
\usepackage{amsmath,amssymb,amsfonts}
\usepackage{bm}
\usepackage{graphicx}
\usepackage{hyperref}
\usepackage{xcolor}
\usepackage{lipsum}
\usepackage{todonotes}
\usepackage{siunitx}

\hypersetup{
  colorlinks=true,
  linkcolor=blue,
  citecolor=blue,
  urlcolor=blue
}

\makeatletter
\let\saved@affiliation\affiliation
\let\saved@email\email
\makeatother

\begin{document}

\title{Interplay of proximity-induced superconductivity and heating \\ in multi-terminal topological insulator-superconductor hybrids}

\author{Benedikt Frohn}
\email{bene.frohn@gmail.com}
 \affiliation{Peter Gr\"unberg Institute (PGI-9), Forschungszentrum J\"ulich and J\"ulich Aachen Research Alliance (JARA), 52425 J\"ulich, Germany}

\author{Rubén Seoane Souto}
\affiliation{Quantum Advanced Research Center (QuARC), Consejo Superior de Investigaciones Científicas (CSIC), Sor Juana Inés de la Cruz 3, 28049 Madrid, Spain}
\affiliation{Instituto de Ciencia de Materiales de Madrid (ICMM), Consejo Superior de Investigaciones Científicas (CSIC), Sor Juana Inés de la Cruz 3, 28049 Madrid, Spain}

  \author{Mingchi Xu}
\affiliation{Department of Physics, University of Basel, Klingelbergstrasse 82, 4056 Basel, Switzerland}

\author{Abdur Rehman~Jalil}
 \affiliation{Peter Gr\"unberg Institute (PGI-9), Forschungszentrum J\"ulich and J\"ulich Aachen Research Alliance (JARA), 52425 J\"ulich, Germany}

 \author{Tobias Schmitt}
 \affiliation{Peter Gr\"unberg Institute (PGI-9), Forschungszentrum J\"ulich and J\"ulich Aachen Research Alliance (JARA), 52425 J\"ulich, Germany}
 
  \author{Omid~Sharifi~Sedeh}
\affiliation{Department of Physics, University of Basel, Klingelbergstrasse 82, 4056 Basel, Switzerland}

\author{Christian Scheller}
\affiliation{Department of Physics, University of Basel, Klingelbergstrasse 82, 4056 Basel, Switzerland}
 
 \author{Vanessa Serrano}
 \affiliation{Peter Gr\"unberg Institute (PGI-9), Forschungszentrum J\"ulich and J\"ulich Aachen Research Alliance (JARA), 52425 J\"ulich, Germany}

\author{Anthony Achtermann}
 \affiliation{Peter Gr\"unberg Institute (PGI-9), Forschungszentrum J\"ulich and J\"ulich Aachen Research Alliance (JARA), 52425 J\"ulich, Germany}

\author{Jin Hee Bae}
 \affiliation{Peter Gr\"unberg Institute (PGI-9), Forschungszentrum J\"ulich and J\"ulich Aachen Research Alliance (JARA), 52425 J\"ulich, Germany}

\author{Anne~Schmidt}
 \affiliation{Peter Gr\"unberg Institute (PGI-9), Forschungszentrum J\"ulich and J\"ulich Aachen Research Alliance (JARA), 52425 J\"ulich, Germany}

\author{Michael Schleenvoigt}
 \affiliation{Peter Gr\"unberg Institute (PGI-9), Forschungszentrum J\"ulich and J\"ulich Aachen Research Alliance (JARA), 52425 J\"ulich, Germany}
 
\author{Albert~Hertel}
 \affiliation{Peter Gr\"unberg Institute (PGI-9), Forschungszentrum J\"ulich and J\"ulich Aachen Research Alliance (JARA), 52425 J\"ulich, Germany}

\author{Kristof~Moors}
\affiliation{Imec, Kapeldreef 75, 3001 Heverlee, Belgium}

\author{Detlev Gr\"utzmacher}
 \affiliation{Peter Gr\"unberg Institute (PGI-9), Forschungszentrum J\"ulich and J\"ulich Aachen Research Alliance (JARA), 52425 J\"ulich, Germany}

 \author{Dominik Zumbühl}
\affiliation{Department of Physics, University of Basel, Klingelbergstrasse 82, 4056 Basel, Switzerland}

\author{Peter Sch\"uffelgen}
 \affiliation{Peter Gr\"unberg Institute (PGI-9), Forschungszentrum J\"ulich and J\"ulich Aachen Research Alliance (JARA), 52425 J\"ulich, Germany}

\date{\today}

\begin{abstract}
Hybrid systems combining superconductors with topological materials provide a promising route towards topological superconductivity, but experimental progress is often limited by interface quality and device complexity.
Here, we realize multiterminal hybrid junctions based on selectively grown topological-insulator nanoribbons with pristine interfaces via ultra-high-vacuum lithography.
This platform enables nonlocal transport measurements in a regime where voltage-dependent Andreev processes coexist with current-induced heating.
We observe pronounced nonlocal conductance features over micrometer length scales, including negative nonlocal conductance under anti-symmetric bias.
By combining experiment with a self-consistent three-terminal transport model, we disentangle electronic and thermal contributions, identify the role of cross-heating, and find signatures consistent with competing crossed Andreev reflection and elastic co-tunnelling processes.
Our results demonstrate robust superconducting proximity coupling throughout the device and establish a platform for multiterminal hybrid devices based on topological insulators.
\end{abstract}

\maketitle

Hybrid superconducting devices based on topological materials provide a platform for engineering proximity-induced superconductivity and exploring nontrivial quantum states.
Semiconducting nanowires have been explored extensively and were initially reported to exhibit signatures consistent with Majorana zero modes~\cite{mourikSignaturesMajoranaFermions2012a}.
Subsequent work has shown, however, that similar local tunnelling signatures can arise from trivial, spatially localized Andreev bound states~\cite{pradaAndreevMajoranaBound2020, pita-vidalNovelQubitsHybrid2027}.

This ambiguity has motivated the development of multiterminal measurements, and in particular three-terminal nonlocal conductance spectroscopy, as a probe of the extended superconducting state rather than only the local density of states near a tunnel barrier~\cite{danonNonlocalConductanceSpectroscopy2020, menardConductanceMatrixSymmetriesThreeTerminal2020a, pugliaClosingInducedGap2021, vanlooElectrostaticControlProximity2023, microsoftquantumInAsAlHybridDevices2023}.
Such measurements enable one to determine whether a proximity-induced superconducting gap extends along the entire device, probe bulk gap closing and reopening, and correlate the response of spatially separated terminals. These capabilities are essential for distinguishing localized end states from a genuinely nonlocal topological regime with well-separated Majorana modes~\cite{laiPresenceAbsenceEndtoend2019,zhangNextStepsQuantum2019}.

Most nanowire-based proposals for topological superconductivity rely on semiconductors with strong spin--orbit coupling, where the topological phase only appears when the chemical potential is tuned into a narrow window set by the Zeeman energy~\cite{lutchynMajoranaFermionsTopological2010b}. Topological insulator (TI) nanowires and nanoribbons offer an alternative platform. Their spin-momentum-locked surface states~\cite{fuSuperconductingProximityEffect2008a} support a topological superconducting phase, under a magnetic flux threading the wire cross-section, over a substantially wider chemical potential window~\cite{cookMajoranaFermionsTopologicalinsulator2011a, cookStabilityMajoranaFermions2012,heffelsRobustFragileMajorana2023a}.
This robustness could provide less ambiguous experimental signatures of topological superconductivity, but proximitized TI devices in nonlocal geometries remain less explored~\cite{fengLongrangeCrossedAndreev2025b}.

\begin{figure*}[t]
    \centering
    \includegraphics[width=0.85\linewidth]{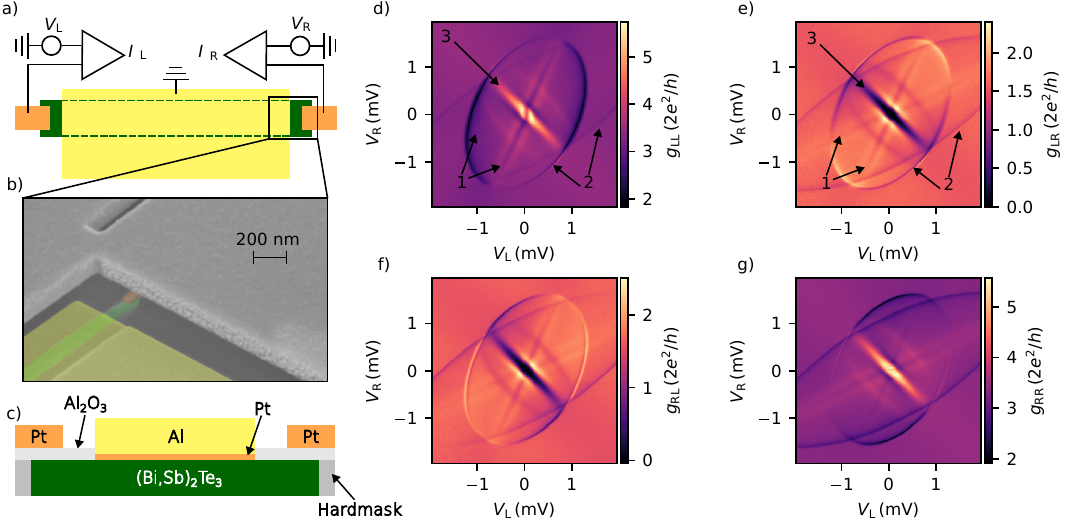}
    \caption{%
        Device overview and differential conductance matrix.
        (a) Multiterminal hybrid device with two biased normal electrodes and a grounded superconducting terminal used for nonlocal spectroscopy.
        (b) False-colour SEM image of one side of a representative device. The superconductor is shown in yellow, the selectively grown topological insulator in green, and the normal electrode in orange.
        (c) Schematic cross section illustrating the material stack.
        (d)--(g) Measured conductance matrix as a function of voltage applied on the left and right sides (see Eq.~\eqref{eq:conductance-matrix}). Arrows mark different features referred to in the main text.
    }
    \label{fig:device}
\end{figure*}

In this work, we present nonlocal electronic transport measurements of a proximitized TI nanoribbon device fabricated by multi-angle stencil lithography combined with selective-area growth (Fig.~\ref{fig:device}a).
This approach enables nonlocal transport experiments in a nominally symmetric multiterminal geometry.
We observe pronounced electronic and thermal cross-features between the two outer normal-conducting terminals, persisting over a ribbon length of \qty{10}{\micro\meter}.
We also consider and apply a three-terminal transport model, which captures the interplay between voltage division, quasiparticle transport, and Joule heating, allowing electronic and thermal contributions to be analysed.

We interpret the nonlocal signal in terms of competing coherent transport processes in superconducting hybrid structures, primarily crossed Andreev reflection (CAR) and elastic co-tunnelling (ECT), which contribute with opposite signs to the nonlocal conductance~\cite{russoExperimentalObservationBiasDependent2005,cadden-zimanskyNonlocalCorrelationsNormalMetal2006,mortenCircuitTheoryCrossed2006,dvirRealizationMinimalKitaev2023a, bordinTunableCrossedAndreev2023a}.
We observe pronounced negative nonlocal conductance under anti-symmetric bias and discuss the interplay of CAR, ECT, and their bias dependence.

Devices are fabricated at the Helmholtz Nano Facility (HNF) \cite{albrechtHNFHelmholtzNano2017} using a double pre-patterned stencil hard mask. The lower mask enables the selective-area growth of tetradymite TIs \cite{jalilSelectiveAreaEpitaxy2023}, whereas the upper mask is used for stencil lithography of electrode and barrier materials that cannot be grown selectively because of their high sticking coefficients \cite{schuffelgenSelectiveAreaGrowth2019}. A detailed description of the fabrication process is provided in Ref.~\cite{frohnProximitizedTopologicalInsulator2026b}.
The TI ribbon is \qty{10}{\micro\meter} long and \qty{200}{\nano\meter} wide,
with a nominal thickness of \qty{20}{\nano\meter} and a nominal stoichiometry
of $(\mathrm{Bi}_{0.25}\mathrm{Sb}_{0.75})_2\mathrm{Te}_3$.
A \qty{3}{\nano\meter} Pt layer is used as a diffusion barrier \cite{schmittAnomalousTemperatureDependence2022a}
for the subsequently deposited \qty{30}{\nano\meter} Al superconducting layer.
An additional \qty{3}{\nano\meter} Pt capping layer is deposited on top, motivated by Ref.~\cite{mazurSpinMixingEnhancedProximity2022a}, although given the comparatively thick Al layer we expect only a minor impact. 
Stoichiometric Al$_2$O$_3$ is deposited by e-beam evaporation under rotation to form tunnel barriers between the TI and the electrodes deposited in the final step.
Normal-metal Pt electrodes of \qty{40}{\nano\meter} thickness are evaporated from the opposite direction. Finally, the entire device is capped with an additional Al$_2$O$_3$ layer.
Importantly, all deposition steps are performed \textit{in situ}, without exposing the device to air. This process is enabled by the pre-patterned hardmasks integrated on the wafer and preserves pristine material interfaces \cite{jalilEngineeringEpitaxialInterfaces2025}.
A false-colour scanning electron microscope (SEM) image of a representative device and a schematic of the material stack are shown in Figs.~\ref{fig:device}b,c.

Measurements are performed with two independently biased normal electrodes while the large superconducting electrode is grounded.
The differential conductance matrix of this setup is given by
\begin{equation}
    g \equiv
    \begin{pmatrix}
        g_{\mathrm{LL}} & g_{\mathrm{LR}} \\
        g_{\mathrm{RL}} & g_{\mathrm{RR}}
    \end{pmatrix}
    \equiv
    \begin{pmatrix}
        \mathrm{d}I_{\mathrm{L}}/\mathrm{d}V_{\mathrm{L}} &
        \mathrm{d}I_{\mathrm{L}}/\mathrm{d}V_{\mathrm{R}} \\
        \mathrm{d}I_{\mathrm{R}}/\mathrm{d}V_{\mathrm{L}} &
        \mathrm{d}I_{\mathrm{R}}/\mathrm{d}V_{\mathrm{R}}
    \end{pmatrix}.
\label{eq:conductance-matrix}
\end{equation}
Here, $g_{\mathrm{LL}}$ and $g_{\mathrm{RR}}$ denote the local conductances at the left and right electrodes as a function of $V_{\mathrm{L}}$ and $V_{\mathrm{R}}$, respectively, while $g_{\mathrm{LR}}$ and $g_{\mathrm{RL}}$ denote the nonlocal conductances. 
Figure~\ref{fig:device}a schematically illustrates the two biased current-to-voltage converters that are used to apply voltages $V_\mathrm{L,R}$ while simultaneously measuring the currents $I_\mathrm{L,R}$.
The measurement scheme is described in detail in the Supplement (Fig. S1).

\begin{figure*}[t]
    \centering
    \includegraphics[width=\textwidth]{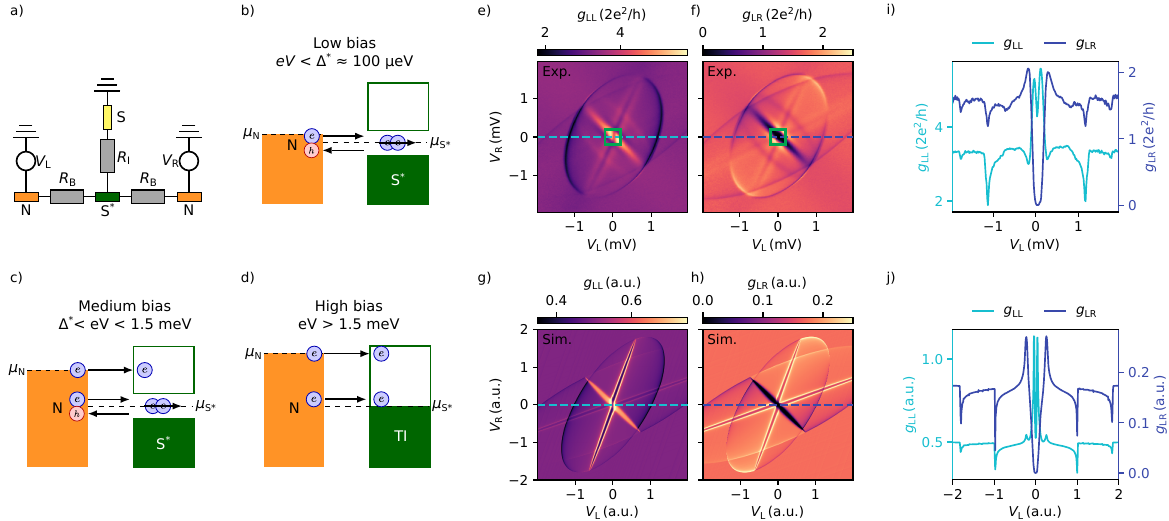}
    \caption{
        Schematic illustration of the underlying transport processes and comparison of experiment and model. (a) Equivalent circuit of the device with barrier resistances $R_\mathrm{B}$ and interface resistance $R_\mathrm{I}$.
        (b),(c),(d) Schematic of different transport processes relevant for different ranges of applied bias: When the applied bias $eV\lesssim \Delta^*$, Andreev reflection is the dominant process. At $\Delta^* \lesssim eV$, normal tunnelling above the induced gap becomes an additional available process. At $ eV \gg \Delta^*$, the induced gap collapses due to heating and Andreev reflection is no longer possible.
        (e),(f) Measured local and nonlocal conductance as a function of voltages applied to the left and right electrodes. Dashed lines indicate the line cuts shown in (i),(j) and green square the bias regime of Fig.~\ref{fig:Negative nonlocal}.
        (g),(h) Corresponding simulations results reproducing the main experimental features.
    }
    \label{fig:2}
\end{figure*}

In an ideally proximitized device~\cite{vanlooElectrostaticControlProximity2023}, the transport can be understood in terms of two tunnelling-coupled normal metal–superconductor (NS) interfaces probing the local density of states of the proximitized TI. The proximity effect induces a gap $\Delta^\ast$ in the wire, and in the weak coupling limit, the local conductances $g_{\mathrm{LL}}$ and $g_{\mathrm{RR}}$ are suppressed for $|eV_{\mathrm{L,R}}|<\Delta^\ast$. If the induced gap extends across the full length of the wire, nonlocal transport is likewise expected to be strongly suppressed at low bias, yielding $g_{\mathrm{LR}},g_{\mathrm{RL}}\approx 0$.

At intermediate biases, $\Delta^\ast < |eV| < \Delta$, quasiparticle transport through the proximitized region becomes possible, and nonlocal conductance is expected to emerge due to processes such as ECT and CAR \cite{pugliaClosingInducedGap2021, vanlooElectrostaticControlProximity2023}. Finally, for $|eV|>\Delta$, transport is dominated by quasiparticle injection into the superconducting lead, such that current preferentially flows to ground and the nonlocal conductance is again suppressed.

As we show below, the measured conductance matrix deviates from this simplified picture, indicating the presence of additional mechanisms that modify the transport. We will argue that these deviations can be consistently understood by taking into account heating effects and an effective resistance to ground.

Figures~\ref{fig:device}d-g show the full conductance matrix, introduced in Eq.~\eqref{eq:conductance-matrix}, as a function of voltages applied to the left and right electrodes.
These measurements show three main features, numbered and marked in Figs.~\ref{fig:device}d,e:
First, two conductance dips following a linear slope in the ($V_\mathrm{L},V_\mathrm{R}$) plane, with $g_\mathrm{LL}$ and $g_\mathrm{RR}$ each having one dip more pronounced while for $g_\mathrm{LR}$ and $g_\mathrm{RL}$ both dips are similar.
Second, ellipses in which the local conductance is suppressed while nonlocal conductance features a non-monotonic behaviour.
And third, an increased local conductance along the anti-symmetric axis, with a corresponding decrease in the nonlocal conductances to near-zero values.

To investigate the origin of these features and to gain further insight into the electronic transport and the effects of heating, we consider a three-terminal Blonder–Tinkham–Klapwijk (BTK) model. The equivalent circuit is shown in Fig.~\ref{fig:2}a. We assume three resistances: The barrier resistances $R_\mathrm{B}$ between the normal electrodes N and the proximitized TI (treated as a superconductor, denoted by S$^*$) as well as an interface resistance $R_\mathrm{I}$ between the superconductor S and S$^*$. In the model, the BTK processes occur at the N-I-S$^*$ interface, where I denotes the insulating barrier. The full model details can be found in the Methods section.

The processes at the N-I-S$^*$ interface are schematically explained in Figs.~\ref{fig:2}b-d.
At low bias, when the applied voltage $V\lesssim \Delta^*$, electrons can enter the proximitized TI, here $\mathrm{S}^*$, via Andreev reflection (Fig.~\ref{fig:2}b).
With increased bias, outside of $\Delta^*$ normal tunnel processes are also possible. These normal tunnelling electrons dissipate energy, heating the device and eventually suppressing the gap and the probability of Andreev reflection (Fig.~\ref{fig:2}c).
This causes the conductance to decrease when the bias is increased.
At high bias, when the gap is fully suppressed, only normal tunnelling remains, and thus the conductance becomes constant (Fig.~\ref{fig:2}d).

Figures~\ref{fig:2}e-j compare the experimental data (top row) with the simulation results (bottom row). Comparing $g_\mathrm{LL}$ in Figs.~\ref{fig:2}e,g, we find good qualitative agreement. We first focus on the linear conductance dips (marked by 1 in Figs.~\ref{fig:device}d,e), which we attribute to induced gaps at the two ends of the ribbon. In the two-dimensional $(V_\mathrm{L},V_\mathrm{R})$ parameter space, these features exhibit a finite slope, indicating that the induced gap signature in the local conductance is shifted by the voltage applied to the normal electrode on the opposite side. In our model, this shift arises from an additional voltage dependent resistance between the superconducting electrode and ground. We attribute this resistance to a parasitic Josephson junction formed by a discontinuity between the superconductor deposited on the TI and the superconducting lead connected to ground. Further details are provided in the Supplement (Fig. S2). At low bias, the expected behaviour is recovered, where the measured signature of the induced gap depends only on the local voltage. The model reproduces these features well, including the asymmetry between the left and right electrodes, for which the induced gap is more pronounced at the corresponding electrode. The full simulated conductance matrix is provided in the Supplement (Fig. S5).

We now turn to the elliptical features (marked by 2 in Figs.~\ref{fig:device}d,e), which we associate with Joule heating at the electrodes. This interpretation is motivated by the shape of the signatures: since the dissipated power depends approximately quadratically on the applied biases, cross-heating between the two electrodes gives rise to closed circular or elliptical contours in the $(V_\mathrm{L},V_\mathrm{R})$ plane, with an asymmetry between the contacts deforming the circle into an ellipse. Increasing bias raises the local temperature and suppresses the local gap, leading to a reduction of the differential conductance. Once the gap is fully suppressed, transport fully enters the normal regime and the conductance increases again. The model captures both the presence and the relative strength of these features, including the regions where the conductance suppression is most pronounced. This interpretation is further supported by the nonlocal conductance $g_\mathrm{LR}$ shown in Figs.~\ref{fig:2}f,h, where the model reproduces the overall structure and the sign of the elliptical features.

Finally, the high local conductance along the anti-symmetric bias configuration (marked by 3 in Figs.~\ref{fig:device}d,e) and the finite nonlocal conductance at high bias support the presence of an additional bias-dependent resistance to ground.
When this resistance is small, the central region is effectively well coupled to ground, such that current predominantly flows locally and the nonlocal conductance is suppressed.
In contrast, when the resistance becomes large, the coupling to ground is reduced and voltage division across the device causes the local potentials to depend on both applied biases and leads to the finite nonlocal conductance.

The line cuts in Figs.~\ref{fig:2}i,j further highlight the good qualitative agreement between simulation and experiment.
Although the model does not include disorder, it captures the main conductance features, consistent with robust induced superconducting correlations in the TI.
Remaining deviations, for example in the detailed shape of the conductance suppression associated with Joule heating, can be explained by disorder and by multiple transport channels with slightly different critical temperatures.

\begin{figure}[t]
    \centering
    \includegraphics[width=\linewidth]{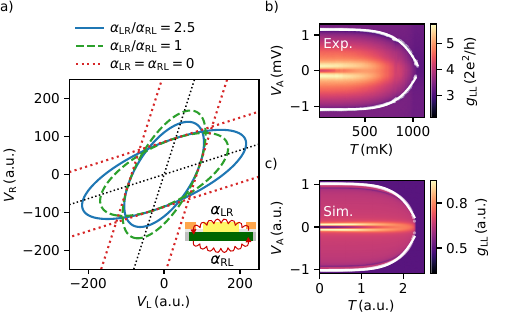}
    \caption{%
        (a) Outline of simplified gap breakdown for different cross-heating ratios $\alpha_\mathrm{LR}/\alpha_\mathrm{RL}$. The inset visualizes the heat flow direction parameterized by $\alpha_\mathrm{RL}$ and $\alpha_\mathrm{LR}$.
        (b),(c) Bias-versus-temperature measurements and simulations used to relate dissipated power to effective temperature, using a single $\gamma$ parameter (see Eq.~\ref{eq:Tnu_main}).
    }
    \label{fig:Heating}
\end{figure}

To reproduce the elliptical heating features, cross-heating between the electrodes is included. We model the local temperature similar to  Ref.~\cite{ibabeJouleSpectroscopyHybrid2023} with $T_\nu$ at each N-I-S$^*$ junction $\nu=\mathrm{L},\mathrm{R}$ as
\begin{equation}
    T_\nu = \bigl(T_0^\gamma + \alpha_{\nu\nu} P_\nu + \alpha_{\nu\bar{\nu}} P_{\bar{\nu}}\bigr)^{1/\gamma},
    \label{eq:Tnu_main}
\end{equation}
where $T_0$ is the bath temperature of the surrounding cryogenic environment (chip and thermal stage), $\gamma$ a fitting parameter, $P_\nu$ the power dissipated at lead $\nu$, $\alpha_{\nu\nu}$ and $\alpha_{\nu\bar{\nu}}$ quantify local and nonlocal (cross-)heating, and $\bar{\nu}$ denotes the opposite lead. The inset of Fig.~\ref{fig:Heating}a illustrates the definition of the cross-heating coefficients $\alpha_{\mathrm{LR}}$ and $\alpha_{\mathrm{RL}}$.

The observed conductance dips occur at a characteristic temperature $T_\nu \simeq T_c$. In the low-temperature limit $T_0 \ll T_c$, Eq.~\ref{eq:Tnu_main} can be approximated by
\begin{equation}
    \mathrm{const} = T_c^{\gamma} = \frac{\alpha_{\nu\nu}}{R_\mathrm{B}} \tilde{V}_\nu^2 + \frac{\alpha_{\nu\bar{\nu}}}{R_\mathrm{B}} \tilde{V}_{\bar{\nu}}^2,
\end{equation}
where we have approximated $P_\nu \approx \tilde{V}_\nu^2/R_\mathrm{B}$, disregarding deviations from conventional Joule heating due to superconductivity that appear at low bias. Here, $\tilde{V}_\nu = V_\nu - V_\mathrm{s}$ is the voltage drop across the left or right contact. The equation above describes an ellipse in the $(V_\mathrm{L},V_\mathrm{R})$ plane. Due to voltage division, $\tilde{V}_\nu$ depends on both applied biases (see Fig.~\ref{fig:2}a), which introduces mixed terms and leads to a tilt of the ellipse axes. This relation demonstrates how different combinations of $\alpha_{\nu\nu}$ and $\alpha_{\nu\bar{\nu}}$ give rise to distinct ellipse contours, as illustrated in Fig.~\ref{fig:Heating}a. In the absence of cross-heating ($\alpha_{\nu\bar{\nu}}=0$), the elliptical contours transform into straight lines determined by the voltage division. Symmetric cross heating ($\alpha_{\mathrm{LR}}=\alpha_{\mathrm{RL}}$) yields equally sized ellipses whose principal axes are tilted by the voltage division.
Good agreement with respect to the ellipse shape and tilt is obtained with $\alpha_{\mathrm{LR}}/\alpha_{\mathrm{RL}} \approx 2.5$, resulting in two ellipses of comparable width but different eccentricity. A comparison of the simulated $g_{\mathrm{LR}}(V_L, V_R)$ for different values of $\alpha$ is provided in the Supplement (Fig. S6).

The exponent $\gamma$ is determined from the bath-temperature dependence of the conductance dips forming the ellipses under anti-symmetric bias $V_\mathrm{A}$, with $V_\mathrm{L}=-V_\mathrm{R}$ (see Fig.~\ref{fig:device}), shown in Fig.~\ref{fig:Heating}b. Since the dissipated powers, and in particular their redistribution by cross-heating, are not directly accessible in the experiment, we describe the dip positions by an effective power law in the applied bias and apply the identical procedure to the simulated data in Fig.~\ref{fig:Heating}c (see Supplemental Material, Sec.~III). Matching experiment and simulation yields $\gamma = 3.75$. Neither Wiedemann--Franz heat transport ($P \propto T^2$) nor electron--phonon coupling ($P \propto T^5$) alone describes the observed $\gamma$; instead, the extracted exponent suggests a mixed heat transport mechanism with a contribution from quasiparticle diffusion, consistent with similar observations reported in Ref.~\cite{ibabeJouleSpectroscopyHybrid2023}.

\begin{figure}
    \centering
    \includegraphics[width=\linewidth]{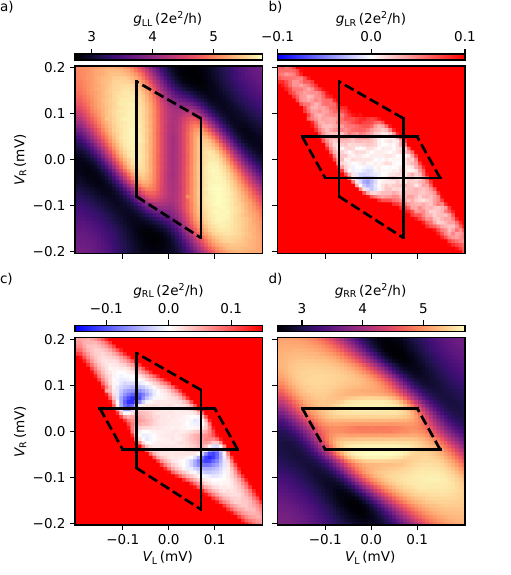}
    \caption{
        (a)--(d) Conductance matrix for low biases. The nonlocal conductances exhibit negative contributions. A guide to the eye marks the induced gaps probed at the two ends of the nanoribbon.
    }
    \label{fig:Negative nonlocal}
\end{figure}

At very low biases, close to or within the induced gap, we observe an additional feature in the nonlocal conductance maps: regions of negative nonlocal conductance (NNLC). Figure~\ref{fig:Negative nonlocal} shows a zoomed-in measurement of the conductance matrix as a function of $V_\mathrm{L}$ and $V_\mathrm{R}$, corresponding to the region marked in green in Figs.~\ref{fig:2}e,f. This feature is not captured by our transport model.

Several distinct NNLC contributions appear in different bias regimes. Small patches occur near the symmetric bias configuration $V_\mathrm{L}=V_\mathrm{R}$ in both $g_\mathrm{LR}$ and $g_\mathrm{RL}$, each within the induced gap probed at the right and left N-I-S* interfaces, as revealed by $g_\mathrm{RR}$ and $g_\mathrm{LL}$, respectively. In $g_\mathrm{RL}$, two pronounced NNLC patches also appear near the anti-symmetric bias configuration $V_\mathrm{L}=-V_\mathrm{R}$. In regions where the nonlocal conductance is close to zero, voltage-division effects are absent, as evidenced by the induced-gap signature being unaffected by the voltage applied to the opposite side of the ribbon.

We find that the nonlocal conductance is suppressed only along $V_\mathrm{R}=-V_\mathrm{L}$, corresponding to the anti-symmetric bias configuration and a low voltage at the device centre relative to the grounded Al. Only in this configuration does the previously discussed parasitic Josephson junction become transparent, providing a low-ohmic connection to ground. 
This condition offers a possible partial explanation for the shape of the region exhibiting NNLC: the background current may be sufficiently suppressed to make near-zero and NNLC observable, as indicated by the white-shaded regions in $g_\mathrm{LR}$ and $g_\mathrm{RL}$ in Figs.~\ref{fig:Negative nonlocal}b,c.
We find strong evidence that the mechanism underlying the NNLC is linked to superconductivity, as the NNLC occurs predominantly within, or close to, the induced gaps in the local conductances.
Consistently, the onset of the pronounced anti-symmetric NNLC shifts to lower bias when decreasing the gap by increasing temperature (see Supplement [Fig. S4]).

Symmetric NNLC contributions have previously been attributed to a competition between crossed Andreev reflection and elastic co-tunnelling in similar systems~\cite{fengLongrangeCrossedAndreev2025b}.
These processes could govern our response as well.
Applying conventional scattering transport theory for a single channel to our multiterminal setup in the low-bias regime~\cite{maianiConductanceMatrixSymmetries2022}, we obtain the following expression for the nonlocal conductance between the normal-conducting electrodes: $G_{\mu\nu} = \mathrm{d} I_\mu / \mathrm{d} V_\nu = (2e^2/h)[\mathcal{T}_{\mu\nu}^\mathrm{he}(E=eV_\nu) - \mathcal{T}_{\mu\nu}^\mathrm{ee}(E=eV_\nu)]$.
The sign of the nonlocal conductance is determined by the relative strength of ECT versus CAR processes for charge carriers injected with energy $E$ set by the voltage $V_\nu$ applied to electrode $\nu\in\{\mathrm{L},\mathrm{R}\}$~\cite{fengLongrangeCrossedAndreev2025b}, with $\mathcal{T}_{\mu\nu}^\mathrm{ee}(E=eV_\nu)$ and $\mathcal{T}_{\mu\nu}^\mathrm{he}(E=eV_\nu)$ the respective probabilities.
In the expression above, the probabilities for ECT and CAR across the central (proximitized) region are assumed to be independent of the voltages applied to the electrodes, $\mathcal{T}_{\mu\nu}(V_\mu, V_\nu, E) = \mathcal{T}_{\mu\nu}(E)$, which is not generally the case.
When this assumption does not hold, the resulting nonlocal conductance deviates from the standard expression and this renders the qualitative interpretation in terms of competing ECT and CAR processes more difficult~\cite{tikhonovCommentLongrangeCrossed2025, fengReplyCommentTikhonov2025}.
As in Ref.~\cite{tikhonovCommentLongrangeCrossed2025}, we refer to this situation as the device being affected by \emph{self-gating} effects.
Considering the nonlocal conductance maps in Fig.~\ref{fig:Negative nonlocal}, with NNLC signatures appearing in different bias regimes that depend on both the relative sign and the strength of $V_\mathrm{L}$ as well as $V_\mathrm{R}$, we can conclude that the low-bias (i.e., where voltage division and heating effects can be neglected) transport properties of the device are governed by a complex interplay of Andreev processes and self-gating effects.

We emphasize that the device length of \(\qty{10}{\micro\meter}\) significantly exceeds the superconducting coherence length of Al (\(\approx\qty{1.6}{\micro\meter}\)). This is particularly relevant because ECT and CAR are phase-coherent processes, and their characteristic length scale is therefore typically limited by the coherence length. While coherence lengths represent average scales, individual mesoscopic states may extend over considerably larger distances. Moreover, Andreev bound states (ABS) localized at defects in the TI ribbon can play an important role as well. Such states may overlap, effectively mediating nonlocal transport and enabling CAR/ECT processes over length scales that exceed the expected coherence length~\cite{hessTrivialAndreevBand2023}.

In conclusion, we demonstrate that stencil-defined, UHV-fabricated hybrid TI–superconductor devices enable systematic multiterminal transport measurements in a well-defined geometry. We show that the interplay between coherent BTK transport and Joule heating generates rich local and nonlocal conductance features, which we capture with a comprehensive transport model. We identify distinct regimes of negative nonlocal conductance and discuss possible microscopic mechanisms underlying them. These results provide a basis for detailed investigations of topological superconductivity in this hybrid platform, particularly when combined with a flux-piercing magnetic field and optimized S–TI(S$^\ast$) coupling enabling a hard induced gap.

\section*{Data availability}
The data and code used in the generation of the main and supplementary
figures are available on Zenodo at
\url{https://doi.org/10.5281/zenodo.25297798}.

\begin{acknowledgments}
    We acknowledge Stefan Trellenkamp and Florian Lentz for their assistance with electron beam lithography and related processes. We further acknowledge useful discussions with Jeroen Danon.
    This work has been supported financially by the German Federal Ministry of Research, Technology and Space (BMFTR) via Quantum Future project “MajoranaChips” (Grant No. 13N15264), and the Deutsche Forschungsgemeinschaft (DFG, German Research Foundation) under Germany's Excellence Strategy – Cluster of Excellence Matter and Light for Quantum Computing (ML4Q) EXC 2004/1 – 39053469 as well as the Spanish Comunidad de Madrid (CM) “Talento Program” (Project No. 2022-T1/IND-24070), the Spanish Ministry of Science, Innovation, and Universities through Grants CEX2024-001445-S (Severo Ochoa Centres of Excellence program) and PID2022-140552NA-I00. Work in Basel was supported by the H2020 Marie Skłodowska–Curie Actions (MSCA) co-funded by the Quantum Science and Technologies at the European Campus (QUSTEC) grant no. 847471, the Swiss National Science Foundation (grant no. 215757), the European Microkelvin Platform (EMP) (grant \#824109), the Georg H. Endress Foundation and the UpQuantVal InterReg.
B.F. also acknowledges support from the German Academic Exchange Service (DAAD), grant number 57647579.
    
\end{acknowledgments}

\section*{Author contributions}
B.F. designed the transport device, led the transport measurements, which were carried out together with M.X., and analysed the experimental data. O.S.S. and C.S. supported the transport measurements. R.S.S. implemented the transport model and performed the numerical simulations. B.F., R.S.S., M.X. and K.M. developed the modelling framework and its application to the experiment. K.M. analysed and interpreted the negative nonlocal conductance. A.H. contributed to the initial analysis and interpretation of the experimental data. A.R.J. and M.S. carried out the material growth. V.S., T.S. and A.S. fabricated the devices used for transport measurements. A.A. fabricated the device used for the TEM characterization, and J.H.B. performed the TEM analysis. D.Z. supervised the experimental work in Basel. D.G. and P.S. supervised the project. B.F., R.S.S., M.X. and K.M. wrote the manuscript with input from all authors.

\section*{Competing interests}
D.Z. and C.S. are co-founders of Basel Precision Instruments. The other authors declare no competing interests.

\section*{Methods}
\label{sec:methods}

\subsection*{Transport model}
\label{subsec:model}
To calculate the current between the system and the metallic leads, we use the BTK model~\cite{blonderTransitionMetallicTunneling1982b}. In this model, the current between the $\nu=\mathrm{L},\mathrm{R}$ leads and the superconductor is given by
\begin{eqnarray}
    I_\nu =\frac{2e}{h} \int_{-\infty}^{\infty} 
   \left[ f(E - V_\nu) - f(E-V_{S^\ast}) \right]\times\nonumber\\ 
   \left[ 1 + A(E) - B(E) \right] \, \mathrm{d}E,
   \label{eq:current_BTK}
\end{eqnarray}
where $f$ is the Fermi distribution function and $V_{S^\ast}$ is the voltage of the central superconductor and $A(E)$ and $B(E)$ are the energy-dependent Andreev and normal reflection amplitudes, given by
\begin{align}
    A(E) &= |a(E)|^2 
        = \frac{u_0^2 v_0^2}{\Gamma^2}, \nonumber\\
    B(E) &= |b(E)|^2 
        = \frac{(u_0^2 - v_0^2)^2 Z^2 (1+Z^2)}{\Gamma^2},
\end{align}
for $E > \Delta$ and 
\begin{align}
    A(E) &= |a(E)|^2 
        = \frac{\Delta^2}{E^2 + (\Delta^2 - E^2)(1+2Z^2)^2},\nonumber\\
    B(E) &= |b(E)|^2 = 1 - A(E), 
\end{align}
for $E < \Delta$. Here, the dimensionless barrier height is $Z$ and $\Gamma \equiv u_0^2 + (u_0^2 - v_0^2) Z^2$. Here, $u_0^2 \equiv (1+\sqrt{E^2-\Delta^2}/E)/2$ and $v_0^2 \equiv 1-u_0^2$ are the Bogoliubov-de Gennes coefficients.

We model the parasitic Josephson junction formed by the superconducting electrode connected to ground as an effective voltage-dependent resistance, using the phenomenological model
\begin{equation}
R_\mathrm{I}(V_\mathrm{s}) = R_\mathrm{N} \left(1 - e^{-|V_\mathrm{s}|/V_0}\right),
\label{eq:R_S}
\end{equation}
which describes the transition from the zero-resistance regime of the parasitic Josephson junction at low bias voltages to the normal resistance \(R_\mathrm{N}\) of the ground electrode for \(V_\mathrm{s} \gg V_0\). Here, \(V_0\) is the characteristic voltage scale controlling the transition between the zero- and finite-resistance regimes. Now, the current through the superconductor can be found by integrating Eq.~\eqref{eq:R_S},
\begin{equation}
    I_\mathrm{s}(V_\mathrm{s}) = \int_{\delta V}^{V_\mathrm{s}} \frac{\mathrm{d}V}{R_\mathrm{I}(V)},
\label{eq:I_S}
\end{equation}
where we have considered $V_\mathrm{s}>0$, although a similar expression can be found for negative $V_\mathrm{s}$. The lower-integration limit is considered to avoid the integral divergence, and considered $\delta V \ll V_\mathrm{s}$ and controls the shape of $I_\mathrm{s}(V_\mathrm{s})$.

Equations~\eqref{eq:current_BTK} and \eqref{eq:R_S} determine the current distribution for a given voltage bias profile. To determine the chemical potential of the superconductor's island, $V_\mathrm{s}$, we impose current conservation $I_\mathrm{L} + I_\mathrm{R} + I_\mathrm{s} = 0$. This equation is solved self-consistently.

\subsection*{Heating effects in the model}
The dissipated power at the N-I-S* interface can be determined using the BTK model, see Ref.~\cite{quirionProximityEffectPlanar2000} and reference therein. The expression for the dissipated power is
\begin{eqnarray}
    P_\nu = \frac{2 G_\mathrm{NN}}{e^2} 
    \int_{-\infty}^{+\infty} \mathrm{d}E \; E 
    \left[ f\!\left(E - V_\nu\right) - f\!\left(E - V_s\right) \right]\times\nonumber\\
    \left[ 1 - A(E) - B(E) \right]\,.
\label{eq:dissipated_power}
\end{eqnarray}
Heat constitutes a pair-breaking mechanism that can suppress the superconducting gap at either end of the system. For simplicity, we consider the gap at the left and right side has the usual BCS gap closing, given by
\begin{equation}
    \Delta_\nu(T_\nu)=\Delta_\nu(T_\nu=0)\tanh\left(1.74\sqrt{\frac{T_\mathrm{c}}{T_\nu-1}}\right)\,,
\end{equation}
for $T_\nu <T_\mathrm{c}$, with $\Delta_\nu=0$ for $T_\nu > T_\mathrm{c}$. In the following, we consider $\Delta_\mathrm{L}(T_\mathrm{L} = 0) = \Delta_\mathrm{R}(T_\mathrm{R} = 0)$, with the critical temperature being $T_\mathrm{c} = \Delta_\mathrm{L}(T_\mathrm{L} = 0) / (1.764 \,k_\mathrm{B})$. We approximate the temperature dependence of $V_0$ by a similar expression,
\begin{equation}
    V_0(T_\mathrm{s})=V_0(T_\mathrm{s}=0) \tanh\left(1.74\sqrt{\frac{T_\mathrm{c}}{T_\mathrm{s} - 1}} \right)\,,
\end{equation}
that describes the closing of the parent gap. For calculations, we consider that the local temperature at the N-S junction is given by
\begin{equation}
    T_\nu = (T_0^\gamma + \alpha_{\nu\nu} P_\nu + \alpha_{\nu\bar{\nu}} P_{\bar{\nu}})^{1/\gamma}\,.
\end{equation}
Here, $T_0$ is the bath temperature, $\alpha_{\nu\nu}$ the heating due to the local current at the $\nu=\mathrm{L},\mathrm{R}$ lead, and $\alpha_{\nu\bar{\nu}}$ the nonlocal one, due to the current at the $\bar{\nu}=\mathrm{R},\mathrm{L}$ lead. To determine the temperature of the superconducting lead, we make the simple approximation
\begin{equation}
    T_\mathrm{s} \approx \frac{T_\mathrm{L} + T_\mathrm{R}}{2}\,.
\end{equation}

Finally, we consider that the magnetic field can reduce the zero-temperature superconducting gap as 
\begin{equation}
    \Delta_\nu(T=0) = \Delta_0\sqrt{1-\frac{B^2}{B_c^2}}\,,
\end{equation}
with $B_\mathrm{c}$ being given by the Chandrasekhar-Clogston limit, $\mu_B B_\mathrm{c} = \Delta_0/\sqrt{2}$ and $\Delta_0$ the gap of the parent superconductor at zero temperature and magnetic field. In our calculations, we consider the parent gap to be equal at both sides.

\bibliography{References}

@article{albrechtHNFHelmholtzNano2017,
  title = {{{HNF}} - {{Helmholtz Nano Facility}}},
  author = {Albrecht, Wolfgang and Moers, Juergen and Hermanns, Bernd},
  year = 2017,
  month = may,
  journal = {Journal of large-scale research facilities JLSRF},
  volume = {3},
  pages = {A112-A112},
  issn = {2364-091X},
  doi = {10.17815/jlsrf-3-158},
  urldate = {2026-05-01},
  copyright = {Copyright (c) 2017 Journal of large-scale research facilities JLSRF},
  langid = {english}
}

@article{blonderTransitionMetallicTunneling1982b,
  title = {Transition from Metallic to Tunneling Regimes in Superconducting Microconstrictions: {{Excess}} Current, Charge Imbalance, and Supercurrent Conversion},
  shorttitle = {Transition from Metallic to Tunneling Regimes in Superconducting Microconstrictions},
  author = {Blonder, G. E. and Tinkham, M. and Klapwijk, T. M.},
  year = 1982,
  month = apr,
  journal = {Physical Review B},
  volume = {25},
  number = {7},
  pages = {4515--4532},
  publisher = {American Physical Society},
  doi = {10.1103/PhysRevB.25.4515},
  urldate = {2026-04-22}
}

@article{bordinTunableCrossedAndreev2023a,
  title = {Tunable {{Crossed Andreev Reflection}} and {{Elastic Cotunneling}} in {{Hybrid Nanowires}}},
  author = {Bordin, Alberto and Wang, Guanzhong and Liu, Chun-Xiao and {ten Haaf}, Sebastiaan L. D. and {van Loo}, Nick and Mazur, Grzegorz P. and Xu, Di and {van Driel}, David and Zatelli, Francesco and Gazibegovic, Sasa and Badawy, Ghada and Bakkers, Erik P. A. M. and Wimmer, Michael and Kouwenhoven, Leo P. and Dvir, Tom},
  year = 2023,
  month = sep,
  journal = {Physical Review X},
  volume = {13},
  number = {3},
  pages = {031031},
  publisher = {American Physical Society},
  doi = {10.1103/PhysRevX.13.031031},
  urldate = {2026-05-01}
}

@article{cadden-zimanskyNonlocalCorrelationsNormalMetal2006,
  title = {Nonlocal {{Correlations}} in {{Normal-Metal Superconducting Systems}}},
  author = {{Cadden-Zimansky}, P. and Chandrasekhar, V.},
  year = 2006,
  month = dec,
  journal = {Physical Review Letters},
  volume = {97},
  number = {23},
  pages = {237003},
  publisher = {American Physical Society},
  doi = {10.1103/PhysRevLett.97.237003},
  urldate = {2026-05-01}
}

@article{cookMajoranaFermionsTopologicalinsulator2011a,
  title = {Majorana Fermions in a Topological-Insulator Nanowire Proximity-Coupled to an $s$-Wave Superconductor},
  author = {Cook, A. and Franz, M.},
  year = 2011,
  month = nov,
  journal = {Physical Review B},
  volume = {84},
  number = {20},
  pages = {201105},
  publisher = {American Physical Society},
  doi = {10.1103/PhysRevB.84.201105},
  urldate = {2026-12-07}
}

@article{cookStabilityMajoranaFermions2012,
  title = {Stability of {{Majorana}} Fermions in Proximity-Coupled Topological Insulator Nanowires},
  author = {Cook, A. M. and Vazifeh, M. M. and Franz, M.},
  year = 2012,
  month = oct,
  journal = {Physical Review B},
  volume = {86},
  number = {15},
  pages = {155431},
  issn = {1098-0121, 1550-235X},
  doi = {10.1103/PhysRevB.86.155431},
  urldate = {2022-12-21},
  langid = {english}
}

@article{danonNonlocalConductanceSpectroscopy2020,
  title = {Nonlocal {{Conductance Spectroscopy}} of {{Andreev Bound States}}: {{Symmetry Relations}} and {{BCS Charges}}},
  shorttitle = {Nonlocal {{Conductance Spectroscopy}} of {{Andreev Bound States}}},
  author = {Danon, Jeroen and Hellenes, Anna Birk and Hansen, Esben Bork and Casparis, Lucas and Higginbotham, Andrew P. and Flensberg, Karsten},
  year = 2020,
  month = jan,
  journal = {Physical Review Letters},
  volume = {124},
  number = {3},
  pages = {036801},
  publisher = {American Physical Society},
  doi = {10.1103/PhysRevLett.124.036801},
  urldate = {2026-07-21}
}

@article{dvirRealizationMinimalKitaev2023a,
  title = {Realization of a Minimal {{Kitaev}} Chain in Coupled Quantum Dots},
  author = {Dvir, Tom and Wang, Guanzhong and {van Loo}, Nick and Liu, Chun-Xiao and Mazur, Grzegorz P. and Bordin, Alberto and {ten Haaf}, Sebastiaan L. D. and Wang, Ji-Yin and {van Driel}, David and Zatelli, Francesco and Li, Xiang and Malinowski, Filip K. and Gazibegovic, Sasa and Badawy, Ghada and Bakkers, Erik P. A. M. and Wimmer, Michael and Kouwenhoven, Leo P.},
  year = 2023,
  month = feb,
  journal = {Nature},
  volume = {614},
  number = {7948},
  pages = {445--450},
  publisher = {Nature Publishing Group},
  issn = {1476-4687},
  doi = {10.1038/s41586-022-05585-1},
  urldate = {2026-05-01},
  copyright = {2023 The Author(s), under exclusive licence to Springer Nature Limited},
  langid = {english}
}

@article{fengLongrangeCrossedAndreev2025b,
  title = {Long-Range Crossed {{Andreev}} Reflection in a Topological Insulator Nanowire Proximitized by a Superconductor},
  author = {Feng, Junya and Legg, Henry F. and Bagchi, Mahasweta and Loss, Daniel and Klinovaja, Jelena and Ando, Yoichi},
  year = 2025,
  month = may,
  journal = {Nature Physics},
  volume = {21},
  number = {5},
  pages = {708--715},
  publisher = {Nature Publishing Group},
  issn = {1745-2481},
  doi = {10.1038/s41567-025-02806-y},
  urldate = {2026-12-07},
  copyright = {2025 The Author(s)},
  langid = {english}
}

@misc{fengReplyCommentTikhonov2025,
  title = {Reply to the {{Comment}} by {{Tikhonov}} and {{Khrapai}} on "{{Long}}-Range Crossed {{Andreev}} Reflection in a Topological Insulator Nanowire Proximitized by a Superconductor"},
  author = {Feng, Junya and Legg, Henry F. and Bagchi, Mahasweta and Loss, Daniel and Klinovaja, Jelena and Ando, Yoichi},
  year = 2025,
  month = sep,
  number = {arXiv:2509.05153},
  eprint = {2509.05153},
  primaryclass = {cond-mat},
  publisher = {arXiv},
  doi = {10.48550/arXiv.2509.05153},
  urldate = {2026-03-04},
  archiveprefix = {arXiv}
}

@article{frohnProximitizedTopologicalInsulator2026b,
  title = {Proximitized {{Topological Insulator Charge Island Fabricated}} via {{In Situ Multi-Angle Stencil Lithography}}},
  author = {Frohn, Benedikt and Schmitt, Tobias and Serrano, Vanessa and Schmidt, Anne and Schleenvoigt, Michael and Hertel, Albert and Bennemann, Benjamin and Jalil, Abdur Rehman and Gr{\"u}tzmacher, Detlev and Sch{\"u}ffelgen, Peter},
  year = 2026,
  month = oct,
  journal = {Nano Letters},
  volume = {26},
  number = {40},
  pages = {13753--13758},
  issn = {1530-6984},
  doi = {10.1021/acs.nanolett.6c02350},
  urldate = {2026-12-07}
}

@article{fuSuperconductingProximityEffect2008a,
  title = {Superconducting {{Proximity Effect}} and {{Majorana Fermions}} at the {{Surface}} of a {{Topological Insulator}}},
  author = {Fu, Liang and Kane, C. L.},
  year = 2008,
  month = mar,
  journal = {Physical Review Letters},
  volume = {100},
  number = {9},
  pages = {096407},
  publisher = {American Physical Society},
  doi = {10.1103/PhysRevLett.100.096407},
  urldate = {2022-12-03}
}

@article{heffelsRobustFragileMajorana2023a,
  title = {Robust and {{Fragile Majorana Bound States}} in {{Proximitized Topological Insulator Nanoribbons}}},
  author = {Heffels, Dennis and Burke, Declan and Connolly, Malcolm R. and Sch{\"u}ffelgen, Peter and Gr{\"u}tzmacher, Detlev and Moors, Kristof},
  year = 2023,
  month = jan,
  journal = {Nanomaterials},
  volume = {13},
  number = {4},
  pages = {723},
  publisher = {Multidisciplinary Digital Publishing Institute},
  issn = {2079-4991},
  doi = {10.3390/nano13040723},
  urldate = {2024-05-30},
  copyright = {http://creativecommons.org/licenses/by/3.0/},
  langid = {english}
}

@article{hessTrivialAndreevBand2023,
  title = {Trivial {{Andreev Band Mimicking Topological Bulk Gap Reopening}} in the {{Nonlocal Conductance}} of {{Long Rashba Nanowires}}},
  author = {Hess, Richard and Legg, Henry F. and Loss, Daniel and Klinovaja, Jelena},
  year = 2023,
  month = may,
  journal = {Physical Review Letters},
  volume = {130},
  number = {20},
  pages = {207001},
  publisher = {American Physical Society},
  doi = {10.1103/PhysRevLett.130.207001},
  urldate = {2026-04-16}
}

@article{ibabeJouleSpectroscopyHybrid2023,
  title = {Joule Spectroscopy of Hybrid Superconductor--Semiconductor Nanodevices},
  author = {Ibabe, A. and G{\'o}mez, M. and Steffensen, G. O. and Kanne, T. and Nyg{\aa}rd, J. and Yeyati, A. Levy and Lee, E. J. H.},
  year = 2023,
  month = may,
  journal = {Nature Communications},
  volume = {14},
  number = {1},
  pages = {2873},
  publisher = {Nature Publishing Group},
  issn = {2041-1723},
  doi = {10.1038/s41467-023-38533-2},
  urldate = {2026-03-04},
  copyright = {2023 The Author(s)},
  langid = {english}
}

@article{jalilEngineeringEpitaxialInterfaces2025,
  title = {Engineering {{Epitaxial Interfaces}} for {{Topological Insulator}} --- {{Superconductor Hybrid Devices}} with {{Al Electrodes}}},
  author = {Jalil, Abdur Rehman and Schmitt, Tobias W. and R{\"u}{\ss}mann, Philipp and Wei, Xian-Kui and Frohn, Benedikt and Schleenvoigt, Michael and Wittl, Wilhelm and Hou, Xiao and Schmidt, Anne and Underwood, Kaycee and Bihlmayer, Gustav and Luysberg, Martina and Mayer, Joachim and Bl{\"u}gel, Stefan and Gr{\"u}tzmacher, Detlev and Sch{\"u}ffelgen, Peter},
  year = 2025,
  journal = {Advanced Quantum Technologies},
  volume = {8},
  number = {3},
  pages = {2400343},
  issn = {2511-9044},
  doi = {10.1002/qute.202400343},
  urldate = {2026-07-21},
  langid = {english}
}

@article{jalilSelectiveAreaEpitaxy2023,
  title = {Selective {{Area Epitaxy}} of {{Quasi-1-Dimensional Topological Nanostructures}} and {{Networks}}},
  author = {Jalil, Abdur Rehman and Sch{\"u}ffelgen, Peter and Valencia, Helen and Schleenvoigt, Michael and Ringkamp, Christoph and Mussler, Gregor and Luysberg, Martina and Mayer, Joachim and Gr{\"u}tzmacher, Detlev},
  year = 2023,
  month = jan,
  journal = {Nanomaterials},
  volume = {13},
  number = {2},
  pages = {354},
  publisher = {Multidisciplinary Digital Publishing Institute},
  issn = {2079-4991},
  doi = {10.3390/nano13020354},
  urldate = {2026-04-12},
  copyright = {http://creativecommons.org/licenses/by/3.0/},
  langid = {english}
}

@article{laiPresenceAbsenceEndtoend2019,
  title = {Presence versus Absence of End-to-End Nonlocal Conductance Correlations in {{Majorana}} Nanowires: {{Majorana}} Bound States versus {{Andreev}} Bound States},
  shorttitle = {Presence versus Absence of End-to-End Nonlocal Conductance Correlations in {{Majorana}} Nanowires},
  author = {Lai, Yi-Hua and Sau, Jay D. and Das Sarma, Sankar},
  year = 2019,
  month = jul,
  journal = {Physical Review B},
  volume = {100},
  number = {4},
  pages = {045302},
  publisher = {American Physical Society},
  doi = {10.1103/PhysRevB.100.045302},
  urldate = {2026-05-01}
}

@article{lutchynMajoranaFermionsTopological2010b,
  title = {Majorana {{Fermions}} and a {{Topological Phase Transition}} in {{Semiconductor-Superconductor Heterostructures}}},
  author = {Lutchyn, Roman M. and Sau, Jay D. and Das Sarma, S.},
  year = 2010,
  month = aug,
  journal = {Physical Review Letters},
  volume = {105},
  number = {7},
  pages = {077001},
  publisher = {American Physical Society},
  doi = {10.1103/PhysRevLett.105.077001},
  urldate = {2026-07-10}
}

@article{maianiConductanceMatrixSymmetries2022,
  title = {Conductance Matrix Symmetries of Multiterminal Semiconductor-Superconductor Devices},
  author = {Maiani, Andrea and Geier, Max and Flensberg, Karsten},
  year = 2022,
  month = sep,
  journal = {Physical Review B},
  volume = {106},
  number = {10},
  pages = {104516},
  publisher = {American Physical Society},
  doi = {10.1103/PhysRevB.106.104516},
  urldate = {2026-03-04}
}

@article{mazurSpinMixingEnhancedProximity2022a,
  title = {Spin-{{Mixing Enhanced Proximity Effect}} in {{Aluminum-Based Superconductor}}--{{Semiconductor Hybrids}}},
  author = {Mazur, Grzegorz P. and {van Loo}, Nick and Wang, Ji-Yin and Dvir, Tom and Wang, Guanzhong and Khindanov, Aleksei and Korneychuk, Svetlana and Borsoi, Francesco and Dekker, Robin C. and Badawy, Ghada and Vinke, Peter and Gazibegovic, Sasa and Bakkers, Erik P. A. M. and P{\'e}rez, Marina Quintero- and Heedt, Sebastian and Kouwenhoven, Leo P.},
  year = 2022,
  journal = {Advanced Materials},
  volume = {34},
  number = {33},
  pages = {2202034},
  issn = {1521-4095},
  doi = {10.1002/adma.202202034},
  urldate = {2026-03-04},
  langid = {english}
}

@article{menardConductanceMatrixSymmetriesThreeTerminal2020a,
  title = {Conductance-{{Matrix Symmetries}} of a {{Three-Terminal Hybrid Device}}},
  author = {M{\'e}nard, G. C. and Anselmetti, G. L. R. and Martinez, E. A. and Puglia, D. and Malinowski, F. K. and Lee, J. S. and Choi, S. and Pendharkar, M. and Palmstr{\o}m, C. J. and Flensberg, K. and Marcus, C. M. and Casparis, L. and Higginbotham, A. P.},
  year = 2020,
  month = jan,
  journal = {Physical Review Letters},
  volume = {124},
  number = {3},
  pages = {036802},
  publisher = {American Physical Society},
  doi = {10.1103/PhysRevLett.124.036802},
  urldate = {2026-07-21}
}

@article{microsoftquantumInAsAlHybridDevices2023,
  title = {{{InAs-Al}} Hybrid Devices Passing the Topological Gap Protocol},
  author = {{Microsoft Quantum} and Aghaee, Morteza and Akkala, Arun and Alam, Zulfi and Ali, Rizwan and Alcaraz Ramirez, Alejandro and Andrzejczuk, Mariusz and Antipov, Andrey E. and Aseev, Pavel and Astafev, Mikhail and Bauer, Bela and Becker, Jonathan and Boddapati, Srini and Boekhout, Frenk and Bommer, Jouri and Bosma, Tom and Bourdet, Leo and Boutin, Samuel and Caroff, Philippe and Casparis, Lucas and Cassidy, Maja and Chatoor, Sohail and Christensen, Anna Wulf and Clay, Noah and Cole, William S. and Corsetti, Fabiano and Cui, Ajuan and Dalampiras, Paschalis and Dokania, Anand and {de Lange}, Gijs and {de Moor}, Michiel and Estrada Salda{\~n}a, Juan Carlos and Fallahi, Saeed and Fathabad, Zahra Heidarnia and Gamble, John and Gardner, Geoff and Govender, Deshan and Griggio, Flavio and Grigoryan, Ruben and Gronin, Sergei and Gukelberger, Jan and Hansen, Esben Bork and Heedt, Sebastian and Herranz Zamorano, Jes{\'u}s and Ho, Samantha and Holgaard, Ulrik Laurens and Ingerslev, Henrik and Johansson, Linda and Jones, Jeffrey and Kallaher, Ray and Karimi, Farhad and Karzig, Torsten and King, Evelyn and Kloster, Maren Elisabeth and Knapp, Christina and Kocon, Dariusz and Koski, Jonne and Kostamo, Pasi and Krogstrup, Peter and Kumar, Mahesh and Laeven, Tom and Larsen, Thorvald and Li, Kongyi and Lindemann, Tyler and Love, Julie and Lutchyn, Roman and Madsen, Morten Hannibal and Manfra, Michael and Markussen, Signe and Martinez, Esteban and McNeil, Robert and Memisevic, Elvedin and Morgan, Trevor and Mullally, Andrew and Nayak, Chetan and Nielsen, Jens and Nielsen, William Hvidtfelt Padk{\ae}r and Nijholt, Bas and Nurmohamed, Anne and O'Farrell, Eoin and Otani, Keita and Pauka, Sebastian and Petersson, Karl and Petit, Luca and Pikulin, Dmitry I. and Preiss, Frank and {Quintero-Perez}, Marina and Rajpalke, Mohana and Rasmussen, Katrine and Razmadze, Davydas and Reentila, Outi and Reilly, David and Rouse, Richard and Sadovskyy, Ivan and Sainiemi, Lauri and Schreppler, Sydney and Sidorkin, Vadim and Singh, Amrita and Singh, Shilpi and Sinha, Sarat and Sohr, Patrick and Stankevi{\v c}, Toma{\v s} and Stek, Lieuwe and Suominen, Henri and Suter, Judith and Svidenko, Vicky and Teicher, Sam and Temuerhan, Mine and Thiyagarajah, Nivetha and Tholapi, Raj and Thomas, Mason and Toomey, Emily and Upadhyay, Shivendra and Urban, Ivan and Vaitiek{\.e}nas, Saulius and Van Hoogdalem, Kevin and Van Woerkom, David and Viazmitinov, Dmitrii V. and Vogel, Dominik and Waddy, Steven and Watson, John and Weston, Joseph and Winkler, Georg W. and Yang, Chung Kai and Yau, Sean and Yi, Daniel and Yucelen, Emrah and Webster, Alex and Zeisel, Roland and Zhao, Ruichen},
  year = 2023,
  month = jun,
  journal = {Physical Review B},
  volume = {107},
  number = {24},
  pages = {245423},
  publisher = {American Physical Society},
  doi = {10.1103/PhysRevB.107.245423},
  urldate = {2025-06-05}
}

@article{mortenCircuitTheoryCrossed2006,
  title = {Circuit Theory of Crossed {{Andreev}} Reflection},
  author = {Morten, Jan Petter and Brataas, Arne and Belzig, Wolfgang},
  year = 2006,
  month = dec,
  journal = {Physical Review B},
  volume = {74},
  number = {21},
  pages = {214510},
  publisher = {American Physical Society},
  doi = {10.1103/PhysRevB.74.214510},
  urldate = {2026-05-01}
}

@article{mourikSignaturesMajoranaFermions2012a,
  title = {Signatures of {{Majorana Fermions}} in {{Hybrid Superconductor-Semiconductor Nanowire Devices}}},
  author = {Mourik, V. and Zuo, K. and Frolov, S. M. and Plissard, S. R. and Bakkers, E. P. A. M. and Kouwenhoven, L. P.},
  year = 2012,
  month = may,
  journal = {Science},
  volume = {336},
  number = {6084},
  pages = {1003--1007},
  issn = {0036-8075, 1095-9203},
  doi = {10.1126/science.1222360},
  urldate = {2020-10-09},
  langid = {english}
}

@article{pita-vidalNovelQubitsHybrid2027,
  title = {Novel Qubits in Hybrid Semiconductor--Superconductor Nanostructures},
  author = {{Pita-Vidal}, Marta and Seoane Souto, Rub{\'e}n and Goswami, Srijit and Andersen, Christian Kraglund and Katsaros, Georgios and Shabani, Javad and Aguado, Ram{\'o}n},
  year = 2027,
  month = apr,
  journal = {Physics Reports},
  volume = {1218},
  pages = {1--112},
  issn = {0370-1573},
  doi = {10.1016/j.physrep.2026.10.002},
  urldate = {2026-12-08}
}

@article{pradaAndreevMajoranaBound2020,
  title = {From {{Andreev}} to {{Majorana}} Bound States in Hybrid Superconductor--Semiconductor Nanowires},
  author = {Prada, Elsa and {San-Jose}, Pablo and {de Moor}, Michiel W. A. and Geresdi, Attila and Lee, Eduardo J. H. and Klinovaja, Jelena and Loss, Daniel and Nyg{\aa}rd, Jesper and Aguado, Ram{\'o}n and Kouwenhoven, Leo P.},
  year = 2020,
  month = oct,
  journal = {Nature Reviews Physics},
  volume = {2},
  number = {10},
  pages = {575--594},
  publisher = {Nature Publishing Group},
  issn = {2522-5820},
  doi = {10.1038/s42254-020-0228-y},
  urldate = {2022-12-21},
  copyright = {2020 Springer Nature Limited},
  langid = {english}
}

@article{pugliaClosingInducedGap2021,
  title = {Closing of the Induced Gap in a Hybrid Superconductor-Semiconductor Nanowire},
  author = {Puglia, D. and Martinez, E. A. and M{\'e}nard, G. C. and P{\"o}schl, A. and Gronin, S. and Gardner, G. C. and Kallaher, R. and Manfra, M. J. and Marcus, C. M. and Higginbotham, A. P. and Casparis, L.},
  year = 2021,
  month = jun,
  journal = {Physical Review B},
  volume = {103},
  number = {23},
  pages = {235201},
  publisher = {American Physical Society},
  doi = {10.1103/PhysRevB.103.235201},
  urldate = {2026-05-01}
}

@article{quirionProximityEffectPlanar2000,
  title = {Proximity {{Effect}} in {{Planar TiN-Silicon Junctions}}},
  author = {Quirion, D. and Lefloch, F. and Sanquer, M.},
  year = 2000,
  month = sep,
  journal = {Journal of Low Temperature Physics},
  volume = {120},
  number = {5},
  pages = {361--380},
  issn = {1573-7357},
  doi = {10.1023/A:1004688720488},
  urldate = {2026-04-16},
  langid = {english}
}

@article{russoExperimentalObservationBiasDependent2005,
  title = {Experimental {{Observation}} of {{Bias-Dependent Nonlocal Andreev Reflection}}},
  author = {Russo, S. and Kroug, M. and Klapwijk, T. M. and Morpurgo, A. F.},
  year = 2005,
  month = jul,
  journal = {Physical Review Letters},
  volume = {95},
  number = {2},
  pages = {027002},
  publisher = {American Physical Society},
  doi = {10.1103/PhysRevLett.95.027002},
  urldate = {2026-05-01}
}

@article{schmittAnomalousTemperatureDependence2022a,
  title = {Anomalous Temperature Dependence of Multiple {{Andreev}} Reflections in a Topological Insulator {{Josephson}} Junction},
  author = {Schmitt, Tobias W. and Frohn, Benedikt and Wittl, Wilhelm and Jalil, Abdur R. and Schleenvoigt, Michael and Zimmermann, Erik and Schmidt, Anne and Sch{\"a}pers, Thomas and Cuevas, Juan Carlos and Brinkman, Alexander and Gr{\"u}tzmacher, Detlev and Sch{\"u}ffelgen, Peter},
  year = 2022,
  month = dec,
  journal = {Superconductor Science and Technology},
  volume = {36},
  number = {2},
  pages = {024002},
  publisher = {IOP Publishing},
  issn = {0953-2048},
  doi = {10.1088/1361-6668/aca4fe},
  urldate = {2024-06-11},
  langid = {english}
}

@article{schuffelgenSelectiveAreaGrowth2019,
  title = {Selective Area Growth and Stencil Lithography for in Situ Fabricated Quantum Devices},
  author = {Sch{\"u}ffelgen, Peter and Rosenbach, Daniel and Li, Chuan and Schmitt, Tobias W. and Schleenvoigt, Michael and Jalil, Abdur R. and Schmitt, Sarah and K{\"o}lzer, Jonas and Wang, Meng and Bennemann, Benjamin and Parlak, Umut and Kibkalo, Lidia and Trellenkamp, Stefan and Grap, Thomas and Meertens, Doris and Luysberg, Martina and Mussler, Gregor and Berenschot, Erwin and Tas, Niels and Golubov, Alexander A. and Brinkman, Alexander and Sch{\"a}pers, Thomas and Gr{\"u}tzmacher, Detlev},
  year = 2019,
  month = sep,
  journal = {Nature Nanotechnology},
  volume = {14},
  number = {9},
  pages = {825--831},
  publisher = {Nature Publishing Group},
  issn = {1748-3395},
  doi = {10.1038/s41565-019-0506-y},
  urldate = {2020-10-09},
  copyright = {2019 The Author(s), under exclusive licence to Springer Nature Limited},
  langid = {english}
}

@misc{tikhonovCommentLongrangeCrossed2025,
  title = {Comment on "{{Long}}-Range Crossed {{Andreev}} Reflection in a Topological Insulator Nanowire Proximitized by a Superconductor" by {{Junya Feng}} et Al},
  author = {Tikhonov, E. S. and Khrapai, V. S.},
  year = 2025,
  month = may,
  number = {arXiv:2505.23490},
  eprint = {2505.23490},
  primaryclass = {cond-mat},
  publisher = {arXiv},
  doi = {10.48550/arXiv.2505.23490},
  urldate = {2026-03-04},
  archiveprefix = {arXiv}
}

@article{vanlooElectrostaticControlProximity2023,
  title = {Electrostatic Control of the Proximity Effect in the Bulk of Semiconductor-Superconductor Hybrids},
  author = {{van Loo}, Nick and Mazur, Grzegorz P. and Dvir, Tom and Wang, Guanzhong and Dekker, Robin C. and Wang, Ji-Yin and Lemang, Mathilde and Sfiligoj, Cristina and Bordin, Alberto and {van Driel}, David and Badawy, Ghada and Gazibegovic, Sasa and Bakkers, Erik P. A. M. and Kouwenhoven, Leo P.},
  year = 2023,
  month = jun,
  journal = {Nature Communications},
  volume = {14},
  number = {1},
  pages = {3325},
  publisher = {Nature Publishing Group},
  issn = {2041-1723},
  doi = {10.1038/s41467-023-39044-w},
  urldate = {2024-04-11},
  copyright = {2023 The Author(s)},
  langid = {english}
}

@article{zhangNextStepsQuantum2019,
  title = {Next Steps of Quantum Transport in {{Majorana}} Nanowire Devices},
  author = {Zhang, Hao and Liu, Dong E. and Wimmer, Michael and Kouwenhoven, Leo P.},
  year = 2019,
  month = nov,
  journal = {Nature Communications},
  volume = {10},
  number = {1},
  pages = {5128},
  publisher = {Nature Publishing Group},
  issn = {2041-1723},
  doi = {10.1038/s41467-019-13133-1},
  urldate = {2026-05-01},
  copyright = {2019 The Author(s)},
  langid = {english}
}

\clearpage
\onecolumngrid
\setcounter{section}{0}
\renewcommand{\theHfigure}{S\arabic{figure}}
\renewcommand{\theHequation}{S\arabic{equation}}
\renewcommand{\theHtable}{S\arabic{table}}
\renewcommand{\theHsection}{S\arabic{section}}
\makeatletter
\let\author\frontmatter@author
\let\affiliation\saved@affiliation
\let\email\saved@email
\let\maketitle\frontmatter@maketitle
\let\and\frontmatter@and
\frontmatter@init
\def\@tempa{\thispagestyle{titlepage}\label{FirstPage}}
\expandafter\def\expandafter\@tempb\expandafter{\titleblock@produce}
\long\def\supp@strip#1\thispagestyle#2\label#3#4\supp@end{\def\titleblock@produce{#1\thispagestyle{#2}#4}}
\expandafter\supp@strip\titleblock@produce\supp@end
\def\title@column#1{\minipagefootnote@init\onecolumngrid\begingroup\let\@footnotetext\frontmatter@footnotetext\ltx@no@footnote#1\endgroup\minipagefootnote@foot}%
\makeatother

\title{Supplemental Material for: Interplay of proximity-induced superconductivity \\ and heating in multi-terminal topological insulator–superconductor hybrids}

\author{Benedikt Frohn}
\email{bene.frohn@gmail.com}
 \affiliation{Peter Gr\"unberg Institute (PGI-9), Forschungszentrum J\"ulich and J\"ulich Aachen Research Alliance (JARA), 52425 J\"ulich, Germany}

\author{Rubén Seoane Souto}
\affiliation{Quantum Advanced Research Center (QuARC), Consejo Superior de Investigaciones Científicas (CSIC), Sor Juana Inés de la Cruz 3, 28049 Madrid, Spain}
\affiliation{Instituto de Ciencia de Materiales de Madrid (ICMM), Consejo Superior de Investigaciones Científicas (CSIC), Sor Juana Inés de la Cruz 3, 28049 Madrid, Spain}

  \author{Mingchi Xu}
\affiliation{Department of Physics, University of Basel, Klingelbergstrasse 82, 4056 Basel, Switzerland}

\author{Abdur Rehman~Jalil}
 \affiliation{Peter Gr\"unberg Institute (PGI-9), Forschungszentrum J\"ulich and J\"ulich Aachen Research Alliance (JARA), 52425 J\"ulich, Germany}

 \author{Tobias Schmitt}
 \affiliation{Peter Gr\"unberg Institute (PGI-9), Forschungszentrum J\"ulich and J\"ulich Aachen Research Alliance (JARA), 52425 J\"ulich, Germany}
 
  \author{Omid~Sharifi~Sedeh}
\affiliation{Department of Physics, University of Basel, Klingelbergstrasse 82, 4056 Basel, Switzerland}

\author{Christian Scheller}
\affiliation{Department of Physics, University of Basel, Klingelbergstrasse 82, 4056 Basel, Switzerland}
 
 \author{Vanessa Serrano}
 \affiliation{Peter Gr\"unberg Institute (PGI-9), Forschungszentrum J\"ulich and J\"ulich Aachen Research Alliance (JARA), 52425 J\"ulich, Germany}

\author{Anthony Achtermann}
 \affiliation{Peter Gr\"unberg Institute (PGI-9), Forschungszentrum J\"ulich and J\"ulich Aachen Research Alliance (JARA), 52425 J\"ulich, Germany}

\author{Jin Hee Bae}
 \affiliation{Peter Gr\"unberg Institute (PGI-9), Forschungszentrum J\"ulich and J\"ulich Aachen Research Alliance (JARA), 52425 J\"ulich, Germany}

\author{Anne~Schmidt}
 \affiliation{Peter Gr\"unberg Institute (PGI-9), Forschungszentrum J\"ulich and J\"ulich Aachen Research Alliance (JARA), 52425 J\"ulich, Germany}

\author{Michael Schleenvoigt}
 \affiliation{Peter Gr\"unberg Institute (PGI-9), Forschungszentrum J\"ulich and J\"ulich Aachen Research Alliance (JARA), 52425 J\"ulich, Germany}
 
\author{Albert~Hertel}
 \affiliation{Peter Gr\"unberg Institute (PGI-9), Forschungszentrum J\"ulich and J\"ulich Aachen Research Alliance (JARA), 52425 J\"ulich, Germany}

\author{Kristof~Moors}
\affiliation{Imec, Kapeldreef 75, 3001 Heverlee, Belgium}

\author{Detlev Gr\"utzmacher}
 \affiliation{Peter Gr\"unberg Institute (PGI-9), Forschungszentrum J\"ulich and J\"ulich Aachen Research Alliance (JARA), 52425 J\"ulich, Germany}

 \author{Dominik Zumb\"uhl}
\affiliation{Department of Physics, University of Basel, Klingelbergstrasse 82, 4056 Basel, Switzerland}

\author{Peter Sch\"uffelgen}
 \affiliation{Peter Gr\"unberg Institute (PGI-9), Forschungszentrum J\"ulich and J\"ulich Aachen Research Alliance (JARA), 52425 J\"ulich, Germany}

\date{\today}
\maketitle

\renewcommand{\thefigure}{S\arabic{figure}}
\renewcommand{\theequation}{S\arabic{equation}}
\renewcommand{\thetable}{S\arabic{table}}
\setcounter{figure}{0}
\setcounter{table}{0}
\setcounter{equation}{0}

\section{Additional experimental details}
\subsection{Measurement setup}

The conductance matrix was measured using a two-sided low-frequency lock-in technique.
On the left side of the device, a DC voltage $V_\mathrm{L}$ generated by a BasPI LNHR DAC was combined with a small AC excitation at frequency $f_\mathrm{L}$, generated by a Signal Recovery 7265 DSP lock-in amplifier operated in internal reference mode.
The DC and AC signals were combined using a resistive summing network consisting of a \SI{10}{\kilo\ohm} series resistor for the DC line, a \SI{390}{\kilo\ohm} series resistor for the AC excitation line, and a \SI{220}{\ohm} shunt resistor to ground.
The resulting voltage was applied to the offset voltage input of a BasPI LNHS current-to-voltage converter.
The current input of the converter was connected to the left ohmic contact of the device.

The current entering the current-to-voltage converter was converted to an output voltage using a gain of $10^{7}$ \si{\volt\per\ampere}.

A low-pass filter with a bandwidth of \SI{3}{\kilo\hertz} was used at the converter output.
The output voltage was then measured by two Signal Recovery 7265 DSP lock-in amplifiers.
One lock-in amplifier was operated in internal reference mode and measured the current response at frequency $f_\mathrm{L}$. This lock-in amplifier measures the current at the source, denoted as $ \partial I_{LL}$.
The second lock-in amplifier was operated in external reference mode and was referenced to the excitation frequency $f_\mathrm{R}$ generated on the opposite side of the device. This lock-in amplifier measures the current $\partial I_{LR}$, so the current injected at the right side, measured at the left side.

An identical measurement circuit was connected to the right side of the device with a symmetric naming scheme. 

This configuration allows simultaneous measurement of the four elements of the differential conductance matrix,
\begin{equation}
g_{ij}
=
\frac{\partial I_{ij}}{\partial V_i},
\qquad
i,j \in \{L,R\}.
\label{eq:conductance_matrix_definition}
\end{equation}

\begin{figure}[t]
  \centering
  \includegraphics[width=\textwidth]{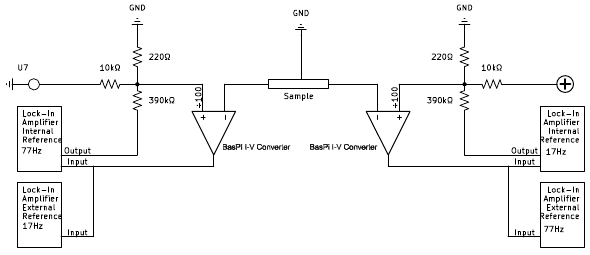}
  \caption{Measurement scheme: Four Lock-in Amplifier are used to measure on two different frequencies $f_\mathrm{L}$ and $f_\mathrm{R}$. The current is measured on each side with both frequencies. The AC-Amplitude is applied via the I-V converter and a voltage divider, which is specifically matched to the I-V converter of Basel Precision Instruments.}
  \label{fig:S1}
\end{figure}

\subsection{Parasitic Josephson junction}
\begin{figure}
    \centering
    \includegraphics[width=0.5\linewidth]{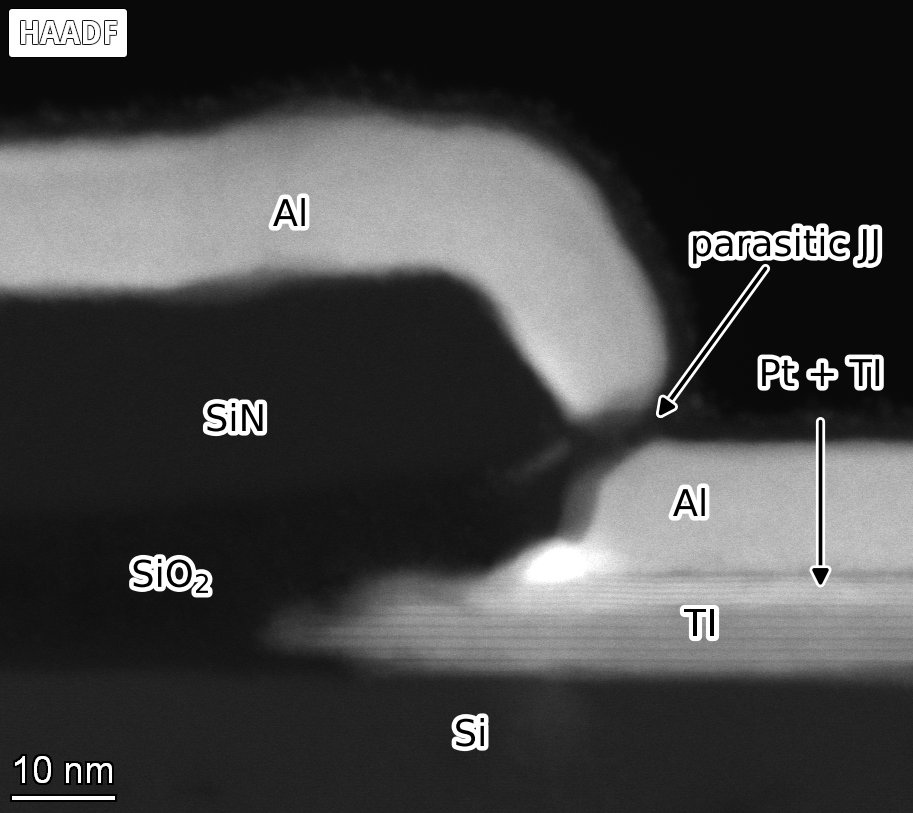}
    \caption{TEM image of a device fabricated by the same process showing a disconnection in the SC. Labels indicate the different materials as well as the suspected placement of the parasitic JJ. At the Al--Pt--TI interface, Pt + TI form a layer discussed in Ref.~\cite{jalilEngineeringEpitaxialInterfaces2025}.}
    \label{fig:TEM}
\end{figure}

Next, we turn to the resistance responsible for the voltage division and additional features arising from this resistance. We find that this additional resistance is likely a parasitic Josephson junction (JJ) caused by a discontinuity in the SC (see Fig.~\ref{fig:TEM} for a device fabricated by the same process).
A phenomenological resistance between the central region and ground, $R_\mathrm{I}(V_{s})=R_\mathrm{N}[1-\exp(-|V_{s}|/V_0)]$ qualitatively reproduces the experimental features, with $R_\mathrm{N}$ being the normal-state interface resistance, $V_{s}$ the voltage of the central part of the system in reference to ground, and $V_0$ a voltage threshold that sets the crossover between vanishing resistance for small $V_{s}$ and $R_\mathrm{I}=R_\mathrm{N}$ for large $V_{s}$.
This model yields a low interface resistance at small bias and a larger, approximately constant resistance at higher bias (see Fig.~\ref{fig:voltage_division}a).
Simulated conductance maps without heating, shown in Figs.~\ref{fig:voltage_division}b,c, reproduce the induced gap at small bias depending solely on the local voltage and a sloped evolution at intermediate bias.

The experimental observations cannot be explained by additional series resistances at the ends of the nanowire. Such contributions would not produce a finite nonlocal conductance at elevated biases, because the current would still flow to ground through the superconductor unhindered. Instead, the voltage-dependent resistance must be located between the TI and ground. Furthermore, its dependence on sample parameters such as temperature and magnetic field, together with its magnitude exceeding typical line resistances, indicates that it is intrinsic to the device rather than originating from the measurement setup. Therefore, we attribute it to a parasitic Josephson junction in the SC.

\begin{figure}
    \centering
    \includegraphics{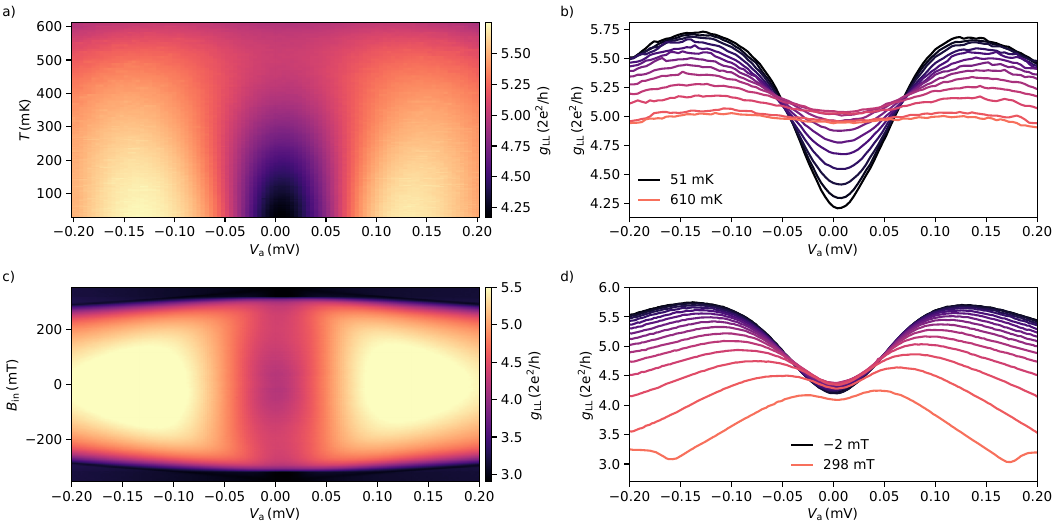}
    \caption{Evolution of the induced gap with temperature and in-plane magnetic field. (a),(c) Local conductance $g_\mathrm{LL}$ as a function of bias and temperature or in-plane magnetic field $B_\mathrm{in}$, respectively. (b),(d) Corresponding line traces highlighting the suppression of the induced gap.}
    \label{fig:gap_T_Bin}
\end{figure}

\begin{figure}
    \centering
    \includegraphics{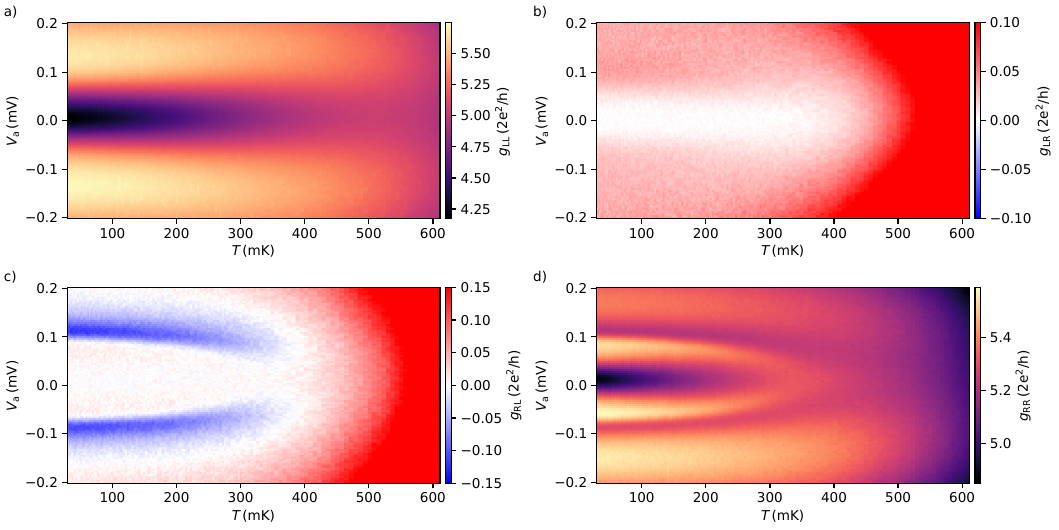}
    \caption{Temperature dependence of the conductance matrix. With increasing temperature, the induced gap is reduced and the negative nonlocal conductance shifts toward lower bias.}
    \label{fig:nonlocal_temperature}
\end{figure}

To further establish the superconducting origin of the low-bias conductance suppression, we track its evolution with temperature and in-plane magnetic field (see Figs~\ref{fig:gap_T_Bin} and \ref{fig:nonlocal_temperature}). In both cases, the feature weakens as superconductivity is suppressed.

The temperature dependence also links the negative nonlocal conductance to superconductivity. As the induced gap is reduced with increasing temperature, the pronounced negative nonlocal feature shifts toward lower bias.

\section{Additional theory / numerics}

\begin{figure}
    \centering
    \includegraphics{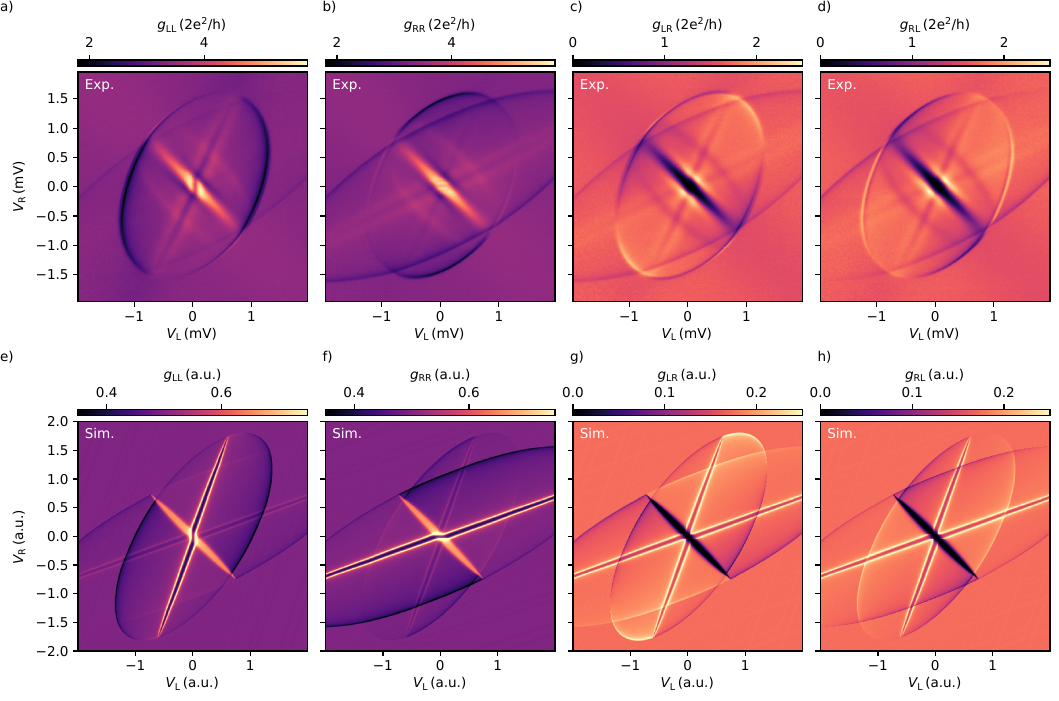}
    \caption{Comparison of the full conductance matrix between experiment [(a)--(d)] and simulation [(e)--(h)]. The model reproduces the main features observed in both the local and nonlocal conductances.}
    \label{fig:full_matrix_comparison}
\end{figure}

For completeness, Fig.~\ref{fig:full_matrix_comparison} shows the full experimental and simulated conductance matrices. The model reproduces the main structures observed in both the local and nonlocal conductances, including the sloped gap features and the heating-induced ellipses.

\begin{figure}
    \centering
    \includegraphics{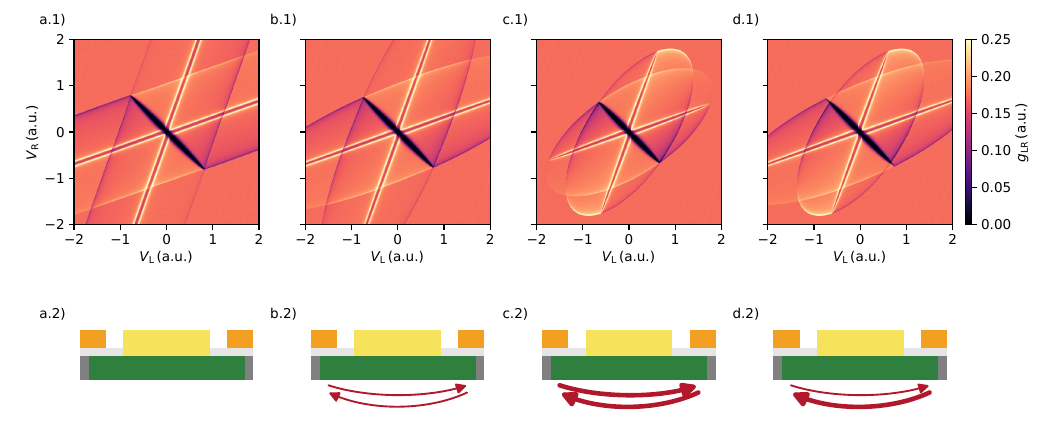}
    \caption{Nonlocal conductance $g_\mathrm{LR}$ as a function of $V_\mathrm{L}$ and $V_\mathrm{R}$ for different cross-heating coefficients $\alpha_\mathrm{LR}$, $\alpha_\mathrm{RL}$ [(a.1)--(d.1)], with schematics indicating the heat flow [(a.2)--(d.2)]. The local coefficients are $\alpha_\mathrm{LL} = \alpha_\mathrm{RR} = \alpha_0$. (a)~$\alpha_\mathrm{LR} = \alpha_\mathrm{RL} = \alpha_0/100$ (negligible cross heating), (b)~$\alpha_\mathrm{LR} = \alpha_\mathrm{RL} = \alpha_0/8$ (weak, symmetric cross heating), (c)~$\alpha_\mathrm{LR} = \alpha_\mathrm{RL} = \alpha_0/2$ (strong, symmetric cross heating), (d)~$\alpha_\mathrm{LR} = \alpha_0/2$, $\alpha_\mathrm{RL} = \alpha_0/5$ (asymmetric cross heating).}
    \label{fig:enter-label}
\end{figure}

\begin{figure*}
    \centering
    \includegraphics{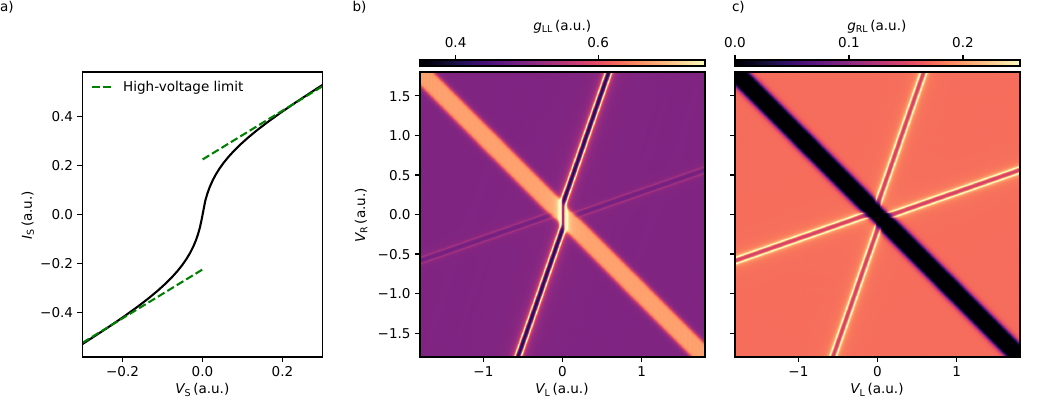}
    \caption{Effect of the parasitic Josephson junction on voltage division. (a) Phenomenological current--voltage characteristic used to model the parasitic junction. (b),(c) Simulated local and nonlocal conductance without heating, isolating the effect of voltage division. When the junction is resistive, the finite potential of the central region produces sloped induced-gap features, whereas at low bias the junction pins the central region to ground.}
    \label{fig:voltage_division}
\end{figure*}

To isolate the effect of voltage division, we consider the model without heating (see Fig.~\ref{fig:voltage_division}). Once the parasitic Josephson junction develops a finite resistance, the central potential is no longer pinned to ground and depends on both applied voltages. This produces the sloped evolution of the induced-gap features. At low bias, where the junction provides a low-resistance path to ground, the conventional dependence on the local bias is recovered, where the local gap only depends on the local voltage.

\begin{figure}
    \centering
    \includegraphics{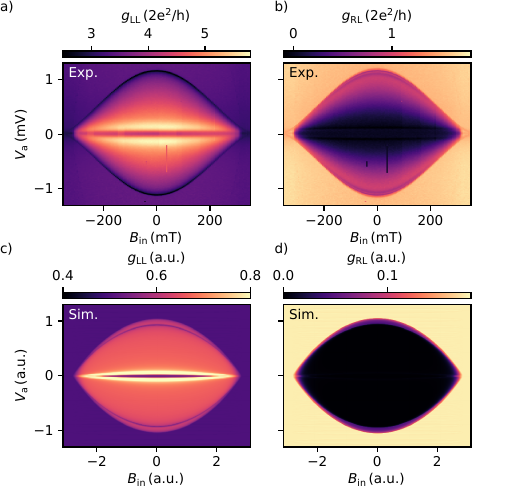}
    \caption{Comparison of experimental and simulated conductance under anti-symmetric bias $V_\mathrm{a}$ and in-plane magnetic field $B_\mathrm{in}$. The simulation captures the evolution of the conductance as the superconducting gap is suppressed with increasing field.}
    \label{fig:Bin_comparison}
\end{figure}

The magnetic-field dependence provides an additional comparison between experiment and the transport model (see Fig.~\ref{fig:Bin_comparison}). Suppression of the superconducting gap with increasing $B_\mathrm{in}$ reproduces the corresponding evolution of the measured conductance.

\section{Extraction of the heating exponent \texorpdfstring{$\gamma$}{gamma}}
\label{sec:gamma}

In the transport model, the local electron temperature at each N--I--S$^*$ junction $\nu = \mathrm{L},\mathrm{R}$ is given by Eq.~(2) of the main text,
\begin{equation}
    T_\nu = \bigl(T_0^{\gamma} + \alpha_{\nu\nu} P_\nu + \alpha_{\nu\bar{\nu}} P_{\bar{\nu}}\bigr)^{1/\gamma},
    \label{eq:S_Tnu}
\end{equation}
where the exponent $\gamma$ characterizes the dominant heat-transport mechanism. A direct fit of Eq.~(\ref{eq:S_Tnu}) to the measured data is not possible, because the powers $P_\mathrm{L}$ and $P_\mathrm{R}$ dissipated at the two contacts, and in particular their redistribution through cross-heating, are not experimentally accessible. We therefore introduce an effective description in terms of the applied voltage,
\begin{equation}
    T = \bigl(T_0^{\tilde{\gamma}} + c |V_\mathrm{a}|\bigr)^{1/\tilde{\gamma}},
    \label{eq:S_Teff}
\end{equation}
where $V_\mathrm{a}$ is the anti-symmetric bias between the normal electrodes ($V_\mathrm{L}=-V_\mathrm{R}$) and $c$ is a prefactor capturing the corresponding effective heating. The effective exponent $\tilde{\gamma}$ absorbs the nonlinear relation between $V_\mathrm{a}$ and the dissipated powers, which arises from the bias-dependent voltage division across the parasitic Josephson junction, the deviation from conventional Joule heating at sub-gap bias, and cross-heating. Consequently, $\tilde{\gamma}$ generally differs from $\gamma$, and $\gamma$ cannot be read off directly from the measurement.

Fitting the temperature dependence of the conductance dips (Fig.~3b of the main text) with Eq.~(\ref{eq:S_Teff}) yields $\tilde{\gamma} \approx 5.4$. To relate $\tilde{\gamma}$ to the microscopic exponent $\gamma$, we simulate the same anti-symmetric bias configuration with the full transport model, which includes voltage division and cross-heating explicitly, extract the dip positions from the simulated conductance (Fig.~3c of the main text), and apply the identical fit. For $\gamma = 3.75$, this yields $\tilde{\gamma}_\mathrm{Model} \approx 5.4$, in agreement with the experiment. Because experimental and simulated data go through the same effective description, the comparison does not depend on the specific form of the voltage-to-power mapping, which the model accounts for explicitly.

\end{document}